%% file: ms.tex
\documentclass[pdflatex,sn-mathphys-num]{sn-jnl}

\usepackage{graphicx}%
\usepackage{multirow}%
\usepackage{amsmath,amssymb,amsfonts}%
\usepackage{amsthm}%
\usepackage{mathrsfs}%
\usepackage[title]{appendix}%
\usepackage{xcolor}%
\usepackage{textcomp}%
\usepackage{manyfoot}%
\usepackage{booktabs}%
\usepackage{algorithm}%
\usepackage{algorithmicx}%
\usepackage{algpseudocode}%
\usepackage{listings}%
\usepackage{orcidlink}
\usepackage{nameref}

\theoremstyle{thmstyleone}%
\theoremstyle{thmstyletwo}%

\theoremstyle{thmstylethree}%

\newcommand{\zdef}{z_{\rm d}}
\newcommand{\zsrc}{z_{\rm s}}

\newcommand{\zlens}{0.856}
\newcommand{\zsource}{2.394}
\newcommand{\zpert}{0.458}
\newcommand{\zcompanion}{0.861}

\newcommand{\msol}{M_{\odot}}
\newcommand{\vdisp}{335 \pm 28}
\newcommand{\vsigmae}{334 \pm 28}

\newcommand{\lensname}{DCLS 0854$-$0424}
\newcommand{\lensshort}{DCLS0854}

\newcommand{\arcsec}{{}^{\prime\prime}}
\newcommand{\arcsecmath}{${}^{\prime\prime}$}
\newcommand{\hst}{HST}
\newcommand{\kmps}{km~s$^{-1}$}
\newcommand{\msigma}{$M_{\rm BH}$--$\sigma$}
\newcommand{\mbhmstar}{$M_{\rm BH}$--$M_\star$}
\newcommand{\logmbh}{\log_{10} (M_{\rm BH} / M_\odot)}
\newcommand{\logmbhval}{\refedit{10.36_{-0.15}^{+0.12}}}

\newcommand{\mstarval}{\refedit{11.68_{-0.04}^{+0.03}}}
\newcommand{\mhaloval}{\refedit{13.80_{-0.09}^{+0.06}}}

\newcommand{\thetaekpc}{15.59 \pm 0.13}
\newcommand{\thetaearcsec}{2.03 \pm 0.02}

\newcommand{\reffkpc}{5.90 \pm 0.08}
\newcommand{\reffarcsec}{0.77 \pm 0.01}

\newcommand{\lightoffset}{\refedit{1.57 \pm 0.06}}

\newcommand{\figref}[1]{Fig.~\ref{#1}}
\newcommand{\secref}[1]{`\nameref{#1}'}
\newcommand{\tabref}[1]{Table~\ref{#1}}
\newcommand{\refcite}[1]{ref. \citep{#1}}

\newcommand{\newedit}[1]{{{#1}}}
\newcommand{\refedit}[1]{{#1}}
\newcommand{\new}[1]{{#1}}

\newcommand{\lstedit}[1]{{#1}}
\newcommand{\grn}[1]{{#1}}


\begin{document}


\title[\lstedit{Ultramassive} black hole in Einstein spiral]{{\lstedit{An ultramassive}} black hole 7.1 Gyr ago in the first \textit{Einstein spiral} gravitational lens}


\author*[1,2,3,4]{\fnm{Anowar J.} \sur{Shajib}\,\orcidlink{0000-0002-5558-888X}}\email{ajshajib@uchicago.edu}

\author[5]{\fnm{Keerthi Vasan} \sur{G.~C.}\,\orcidlink{0000-0002-2645-679X}}

\author[6]{\fnm{Glenn G.} \sur{Kacprzak}\,\orcidlink{0000-0003-1362-9302}}

\author[7,8]{\fnm{Kim-Vy H.} \sur{Tran}\,\orcidlink{0000-0001-9208-2143}}

\author[6]{\fnm{Karl} \sur{Glazebrook}\,\orcidlink{0000-0002-3254-9044}}

\author[9]{\fnm{Tucker} \sur{Jones}\,\orcidlink{0000-0001-5860-3419}}

\author[10]{\fnm{Geraint F.} \sur{Lewis}\,\orcidlink{0000-0003-3081-9319}}

\author[7,8]{\fnm{Nandini} \sur{Sahu}\,\orcidlink{0000-0003-0234-6585}}

\author[6]{\fnm{Tania M.} \sur{Barone}\,\orcidlink{0000-0002-2784-564X}}

\author[1,11]{\fnm{Hannah} \sur{Skobe}\,\orcidlink{0000-0003-0516-3485}}

\author[12]{\fnm{Yuguang} \sur{Chen}\,\orcidlink{0000-0003-4520-5395}}

\author[9]{\fnm{Sunny M.} \sur{Rhoades}\,\orcidlink{0009-0007-0184-8176}}

\author[7]{\fnm{Rodrigo} \sur{C\'ordova~Rosado}\,\orcidlink{0000-0002-7967-7676}}

\affil*[1]{\orgdiv{Department  of  Astronomy  \&  Astrophysics}, \orgname{University  of Chicago}, \orgaddress{\state{IL} \postcode{60615}, \country{USA}}}

\affil[2]{\orgdiv{Kavli Institute for Cosmological Physics}, \orgname{University  of Chicago}, \orgaddress{\state{IL} \postcode{60615}, \country{USA}}}

\affil[3]{\orgdiv{Center for Astronomy, Space Science and Astrophysics}, \orgname{Independent University, Bangladesh}, \city{Dhaka}, \country{Bangladesh}}

\affil[4]{NHFP Einstein Fellow}

\affil[5]{\orgname{The Observatories of the Carnegie Institution for Science}, \orgaddress{\street{813 Santa Barbara Street}, \city{Pasadena}, \state{CA} \postcode{91101}, \country{USA}}}

\affil[6]{\orgdiv{Centre for Astrophysics and Supercomputing}, \orgname{Swinburne University of Technology}, \orgaddress{\street{PO Box 218}, \city{Hawthorn}, \state{VIC} \postcode{3122}, \country{Australia}}}


\affil[7]{\orgdiv{Center for Astrophysics}, \orgname{Harvard \& Smithsonian}, \orgaddress{\city{Cambridge}, \state{MA}, \postcode{02138}, \country{USA}}}

\affil[8]{\orgname{University of New South Wales}, \orgaddress{\state{NSW} \postcode{2052}, \country{Australia}}
}

\affil[9]{\orgdiv{Department of Physics and Astronomy}, \orgname{University of California, Davis}, \orgaddress{\street{1 Shields Ave}, \city{Davis}, \state{CA} \postcode{95616}, \country{USA}}}

\affil[10]{\orgdiv{Sydney Institute for Astronomy, School of Physics, A28}, \orgname{The University of Sydney}, \orgaddress{\state{NSW} \postcode{2006}, \country{Australia}}}

\affil[11]{\orgdiv{McWilliams Center for Cosmology and Astrophysics, Department of Physics}, \orgname{Carnegie Mellon University}, \orgaddress{\city{Pittsburgh}, \state{PA} \postcode{15213}, \country{USA}}}

\affil[12]{\orgdiv{Department of Physics}, \orgname{The Chinese University of Hong Kong}, \orgaddress{\city{Shatin, N.T.}, \state{Hong Kong SAR}, \country{China}}}

%
\abstract{
    Supermassive black holes (SMBHs) reside in the centres of most galaxies, \refedit{with the most massive of them, ultramassive black holes (UMBHs), found in the most massive galaxies}. Their masses correlate tightly with the stellar and halo properties of their hosts across vastly different physical scales \citep{Kormendy95, Magorrian98, Ferrarese00}. These correlations likely reflect coevolution with their host galaxies over cosmic time \citep{Kormendy13}, and constraining their origin is key to understanding galaxy formation \citep{Decarli10, Merloni10, Ding20}. Direct observational constraints on these relations at earlier epochs are scarce, since stellar- or gas-dynamical methods are \refedit{typically} confined to the local Universe \citep{McConnell11}. Here we report the detection of \refedit{a UMBH} with a lookback time of 7.1 Gyr at the centre of the main deflector galaxy in the strong gravitational lens system \lensname. This system exhibits a novel lens configuration we call an \textit{Einstein spiral}, with three radially elongated lensed images. One of these images lies near the centre of the main lens galaxy, providing sensitivity to the inner mass distribution and the UMBH mass.
This inactive \refedit{UMBH} is roughly \refedit{40 times} heavier than the actively accreting SMBHs in galaxies with the same stellar mass at its epoch, offering a rare observational window into the coevolution of galaxies and their central black holes across cosmic time.
    }




\maketitle



\begin{figure}[!h]
    \centering
    \includegraphics[width=0.8\textwidth]{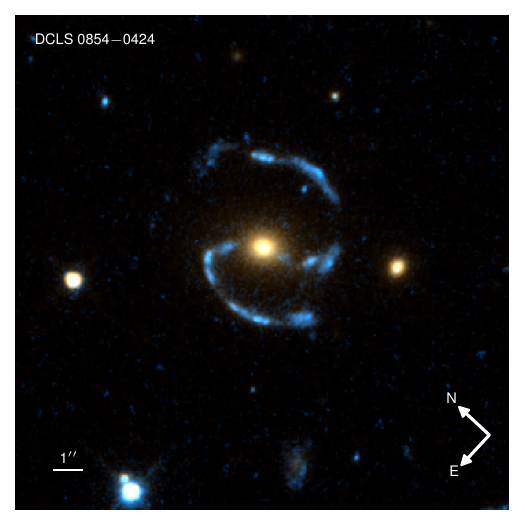}
    \caption{\label{fig:hst_image} 
    \textbf{HST imaging of \lensshort.} The illustrated false-color composite is made from the F140W and F200LP filters of the HST Wide Field Camera 3 (WFC3) \refedit{using an asinh colour stretch following the algorithm of the \textsc{fitscut} software (\url{https://github.com/spacetelescope/fitscut})}. The central deflector galaxy G1 ($\zdef = \zlens$) is at the centre of the image, with a companion galaxy G2 located to the southwest (confirmed to have a redshift very similar to G1). The perturber, tagged with P, is in the foreground of G1 with $z_{\rm P} = \zpert$. The lensed arcs are from a background source galaxy at $\zsrc = \zsource$. The scale bar is 1\arcsecmath\, and the arrows show North and East. The remarkable configuration of this `Einstein spiral' resembles the morphology of a canonical barred spiral galaxy. The three `radial' images (originating from three source components) near the centre of the deflector galaxy allow us to constrain its central mass distribution, including the central black hole mass.
    }
\end{figure}

We observed the gravitational lens system \lensname\ (hereafter, \lensshort) with the {Hubble} Space Telescope (HST) imaging as part of the ASTRO3D Galaxy Evolution with Lenses (AGEL) survey \citep{Tran22, Barone25}. This system was identified as a potential gravitational lens through a machine-learning search in the Dark Energy Camera Legacy Survey (DECaLS) imaging datasets \citep{Jacobs19, Jacobs19a}. High-resolution HST imaging (\figref{fig:hst_image}) reveals the system's unique morphology, resembling a canonical barred spiral galaxy. Spectroscopic follow-ups with the W.~M.~Keck Observatory confirmed its lens nature through a redshift measurement of the central deflector galaxy G1, $\zdef = \zlens$, and of the background galaxy, $\zsrc = \zsource$, which appears magnified and distorted due to the bending of its light path by the gravitational effect of mainly G1 \citep{Barone25}. Additionally, Keck spectroscopy measured the redshift of the nearby line-of-sight galaxy G2, $z_{\rm G2} = \zcompanion$, confirming it as a member of G1's group.

\begin{figure}[!h]
    \centering
    \includegraphics[width=\columnwidth]{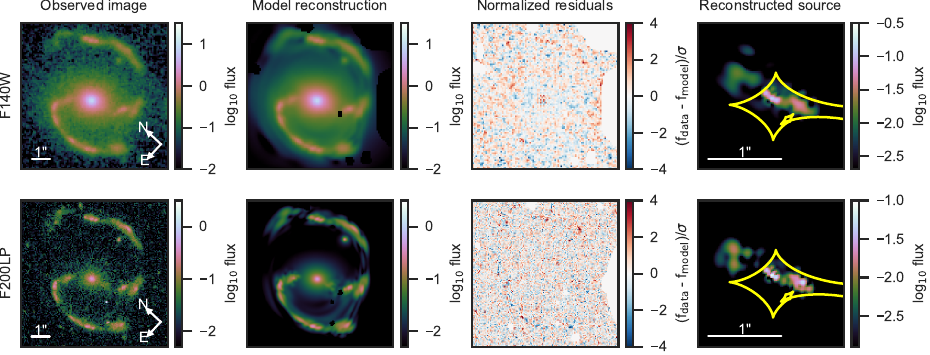}
    \caption{\label{fig:lens_model}
    \textbf{Best-fit lens model for \lensshort.} The lens model was fitted to the pixel-level information in the HST imaging data using \textsc{lenstronomy} \citep{Birrer18, Birrer21a}. The top row corresponds to the F140W filter, and the bottom row corresponds to the HST WFC3 F200LP filter. The first column shows the observed imaging data, the second shows the model-based reconstruction, the third shows the normalised residuals, and the last shows the reconstructed source with the caustics (yellow lines) overlaid. The relevant panels include a scale bar showing 1\arcsecmath\ and arrows indicating North and East. The reconstructed source's position relative to the caustic explains the emergence of the Einstein spiral. Two components in the elongated source lie within the diamond caustic, spanning from one fold to another, while a third component lies outside. Therefore, two sets of four images in canonical fold configurations from the first two, and a double image from the third, are oriented to create the spiral configuration. Each of the three sets of images has one radial image.
    }
\end{figure}

We performed lens modelling with \textsc{lenstronomy} \citep{Birrer18, Birrer21a} by jointly fitting the obtained HST imaging in two filters (\figref{fig:lens_model}). Our best-fit lens model shows that the spiral morphology is emulated by three radially elongated images (hereafter, radial images), combined with the usual tangential arcs or images, generated from three distinct spatial components of the lensed background source. Combined with the measured redshifts from \refcite{Barone25}, our well-fit lens model shows that gravitational lensing produced the entire spiral shape. \lensshort\ is the first system observed with such a spiral-shaped image morphology. Extending the terminology from a canonical Einstein ring, we call this morphology an \textit{Einstein spiral}.

Whereas typical Einstein rings or partial arcs provide information on the mass distribution near the galaxy's half-light radius \citep{Tan24, Sheu25}, \lensshort\ contains information on the mass distribution from the central region up to the Einstein radius, thanks to radial images spanning this range. \newedit{\refedit{In particular}, the innermost image is projected approximately 1.8 kiloparsecs away from the centre of the main deflector galaxy, which provides information on its central black hole mass \citep[e.g.,][]{Nightingale23}.} Harnessing this rich information content through a joint modelling of the lens imaging and stellar velocity dispersion (measured as $\sigma_{\rm e} = 334 \pm 28$ km s$^{-1}$ from Keck spectroscopy; see \secref{sec:methods}), we simultaneously constrained the central black hole mass and the stellar and dark matter distributions of G1. In our lens model, we explicitly accounted for the perturbative lensing effects from G2 and the foreground perturber P ($z_{\rm P} = \zpert$) by ray tracing through multiple lens planes.


The Bayesian inference posterior yields a central black hole mass of $\logmbh = \logmbhval$, \refedit{classifying it as a UMBH (i.e., a black hole with $\logmbh > 10$).} 
\newedit{Compared to a lens model that excludes the central black hole, the difference in the \refedit{Bayesian model evidence is $\Delta \ln \mathcal{Z} = 4.3$}, which \refedit{strongly disfavours} the \refedit{no-black-hole} model (\refedit{$\Delta \ln \mathcal{Z} > 3$}) \citep{Raftery95}. Alternatively, the chi-square difference evaluated at the maximum \textit{a posteriori} (MAP) parameters of the two models is $\Delta \chi^2_{\rm MAP} \approx \refedit{14.4}$ for one additional degree of freedom, which translates to a $z$-score of $\sqrt{\Delta \chi^2_{\rm MAP}} \approx \refedit{3.8}$. Thus, the \refedit{no-black-hole} model is excluded at the \refedit{3.8$\sigma$ confidence} level.} 

Two gravitational lenses with a single radial image each were previously used to constrain the masses of their central black holes, at redshifts 0.167 and 0.44  \citep{Nightingale23, Melo-Carneiro25}. Thus, our measurement extends the reach of lensing-based measurement of the central black hole mass by almost a factor of 2 in redshift. The commonly employed method of stellar or gas dynamics to measure the SMBH mass in its inactive state generally cannot reach beyond the local Universe (i.e., $z \lesssim 0.03$) \citep{McConnell11}. Only recently has JWST enabled dynamical measurement of the mass of an inactive SMBH in a gravitationally \textit{lensed} galaxy at $z\sim2$, thanks to lensing magnification spatially resolving the SMBH's sphere of influence \citep{Newman25}. However, dynamical methods for measuring black hole masses in lensed galaxies require selecting systems with high magnification. As a result, dynamical measurements of central black hole mass at high redshift have been made mostly in the active accretion state, that is, for active galactic nuclei (AGNs) \citep{Abuter24, Liao25}. AGNs can also be used to measure central black hole mass through spectral fitting \citep{McLure04, Peterson04, Shen13} or reverberation mapping techniques \citep{Blandford82, Peterson93, Williams21}. However, directly measuring the stellar velocity dispersion of galaxies hosting AGNs is challenging; thus, probing the \msigma\ relation with these techniques requires narrow-line surrogates for velocity dispersion measurements \citep{Salviander07}. Therefore, Einstein spirals, and generally systems with single radial images, remain a useful, direct probe of the \msigma\ relation between $0.03 \lesssim z \lesssim 1$.

\begin{figure}[!h]
    \centering
    \includegraphics[width=0.8\textwidth]{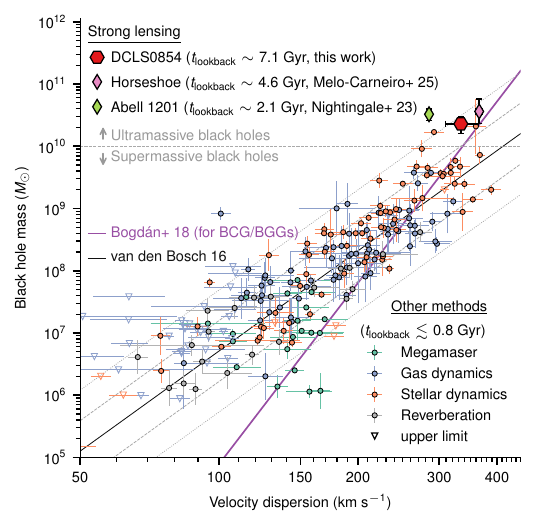}
    \caption{\label{fig:m_sigma}
    \textbf{The \msigma\ relation.} The \refedit{UMBH} in \lensshort\ (\refedit{red hexagon}) is \refedit{1.5$\sigma$ above} the locally observed \msigma\ relation across a large mass range (shown in coloured points, as labelled in the bottom-right legend) \citep{vandenBosch16}. We trace the 1$\sigma$ and 2$\sigma$ scatter around the \msigma\ relation with dashed and dotted lines, respectively. \refedit{The \msigma\ relation for brightest cluster galaxies (BCGs) and brightest group galaxies (BGGs) from \refcite{Bogdan18} is shown with the purple line; it is steeper than the general \msigma\ relation and is in good agreement with our measured UMBH mass.} Two other strong-lensing-based \refedit{UMBH} mass measurements from the literature are also plotted with \refedit{lime and pink} diamonds \citep{Nightingale23, Melo-Carneiro25}. 
    }
\end{figure}

\figref{fig:m_sigma} places our measured \refedit{UMBH} mass in the context of the \msigma\ relation. The \msigma\ relation is considered the most fundamental scaling relation involving SMBH masses \citep{vandenBosch16, Shankar25}. Because an \refedit{SMBH's} sphere of influence is typically an order of magnitude smaller than a galaxy's half-light radius, the tight correlations between black hole mass and velocity dispersion -- along with stellar mass and dark-matter properties on even larger scales -- point to a long-term, symbiotic coevolution between galaxies and their central black holes. \refedit{Our measured UMBH mass lies 1.5$\sigma$ above the \msigma\ relation from \refcite{vandenBosch16}, which spans a wide mass range and several measurement techniques. We note that our black hole mass and velocity dispersion are not fully independent, since we jointly fit the measured velocity dispersion with the imaging data in our lens model (see \secref{sec:methods}). However, this covariance does not affect our conclusions. The offset from the relation is dominated by the relation's 0.49~dex intrinsic scatter, and even a perfect positive or negative correlation between the two quantities would change the offset by at most 1.4--1.7$\sigma$. Moreover, the marginalised posterior of the black hole mass already accounts for the velocity dispersion uncertainty, and it exceeds $10^{10}\,\msol$ at the 2.4$\sigma$ level. The \msigma\ relation is, however, steeper for BCGs and BGGs, whose SMBH masses correlate more tightly with the total gravitating mass of their host groups and clusters \citep[purple line in \figref{fig:m_sigma};][]{Bogdan18}, and our UMBH mass is consistent with this relation (0.7$\sigma$). Interestingly, our measured UMBH shows a similar grouping to the two previously measured UMBHs in strong lenses, which lie above the relation from \refcite{vandenBosch16} -- Abell 1201 at 2.8$\sigma$ \citep{Nightingale23} and the Horseshoe lens at 1.6$\sigma$ \citep{Melo-Carneiro25} -- but closer to the BCG and BGG relation. This grouping possibly reflects that such massive strong-lensing galaxies tend to be BCGs or BGGs (as is G1, which resides in a group-scale halo), which at these velocity dispersions host more massive black holes than predicted by the general relation.}

\refedit{A larger sample of UMBHs from strong lenses will test whether such systems follow a distinct scaling relation tied to host or environmental properties, or to redshift, constraining the physical processes driving the growth of the most massive black holes.}
If the local relation breaks down at high redshift, it would point to asynchronous evolution, such as black-hole-first or galaxy-first growth, before the locally observed relation settles in. \refedit{Recent JWST studies have found overmassive black holes at very high redshifts, suggesting black-hole-first growth in at least some systems \citep{Goulding23, Harikane23, Furtak24, Maiolino24}, although many of these may be consistent with the local scaling relations once selection effects are taken into account \citep{Ding23, Li25, Silverman25}.}

\begin{figure}[!h]
    \centering
    \includegraphics[width=0.8\textwidth]{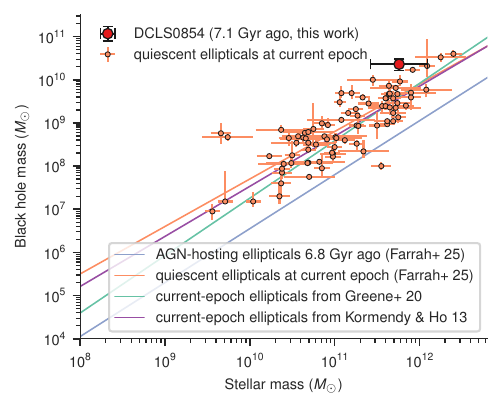}
    \caption{\label{fig:mbh_mstar}
\textbf{The \mbhmstar\ scaling relation.} The \refedit{UMBH} in \lensshort\ (\refedit{red circle}\grn{; plotted with the SED-based stellar mass of G1, see \secref{sec:validation}}) lies \refedit{$1.3\sigma$} above the \mbhmstar\ scaling relation (orange line) for SMBHs in quiescent elliptical galaxies at $z \sim 0$ (i.e., current epoch; orange points) \citep{Farrah25}. \refedit{The uncertainty of the mean scaling relation, the intrinsic scatter, and the uncertainties of our measured black hole and stellar masses are accounted for in the computed $\sigma$ difference.} \refedit{We also illustrate the scaling relations for current-epoch ellipticals from \refcite{Kormendy13} (purple line) and \refcite{Greene20} (green line) for comparison; they are consistent with the relation from \refcite{Farrah25} at the stellar mass of \lensshort.} The same scaling relation for SMBHs in AGNs at $z \sim 0.8$, i.e., $t_{\rm lookback} = 6.8$ Gyr, is traced with the blue line after accounting for measurement and selection biases \citep{Farrah25}. 
    \newedit{The \refedit{UMBH is 2.4$\sigma$} above this mean scaling relation for \refedit{AGN hosts at a redshift close to that of G1} ($\zdef = \zlens$).} \refedit{Our measured UMBH has a Bayesian classification probability of 0.92 to belong to the inactive population at $z \sim 0$ over the actively accreting population at $z \sim 0.8$, assuming equal prior weights for the two populations.} This finding is consistent with the `downsizing' scenario of SMBH growth, where more massive SMBHs have assembled earlier in cosmic time.
    }
\end{figure}

In \figref{fig:mbh_mstar}, we compare our measurement with two \mbhmstar\ relations from \refcite{Farrah25}: one for quiescent elliptical galaxies at $z \sim 0$, which are the local-Universe analogues \new{and likely descendants of G1 \citep{Behroozi19}}, and the other for elliptical galaxies hosting AGNs at $z \sim 0.8$. As with the \msigma\ relation, any redshift-dependent trend in the \mbhmstar\ relation (or the lack thereof) would also reveal drivers of galaxy evolution. Selecting elliptical galaxies as the SMBH \refedit{or UMBH} hosts, as in G1, simplifies this investigation by narrowing the possible astrophysical processes to consider, since elliptical galaxies evolve fairly passively after emerging onto the red sequence \citep{Farrah23}. 
\refedit{Our measured UMBH lies 1.3$\sigma$ above the local scaling relation for inactive SMBHs and 2.4$\sigma$ above the scaling relation of the $z \sim 0.8$ AGNs, after accounting for the intrinsic scatter and uncertainties of the relations and of our measurements. Based on a Bayesian classification with equal priors, our UMBH has a 92\% probability of belonging to the $z \sim 0$ ellipticals rather than the $z \sim 0.8$ AGN-hosting ellipticals.} 



One explanation for the observed difference in \mbhmstar\ scaling relations by \refcite{Farrah25} between $z \sim 0$ quiescent ellipticals and those hosting AGNs at $z \sim 0.8$ is the `downsizing' scenario \citep{Merloni08}. In this scenario, relatively more massive SMBHs have assembled earlier in cosmic time. Consequently, the $z \sim 0.8$ SMBHs in AGNs, which are still growing through accretion, would have smaller masses than the quiescent ones observed at the same or smaller redshift, which had already grown most of their mass before $z \sim 0.8$. However, measurement biases and systematics stemming from dependencies on other astrophysical factors could not be ruled out as contributors to the difference \citep{Farrah25, Shankar16, Shankar25}.

The \refedit{UMBH} presented here illustrates a case in which \refedit{a black hole more massive than those} typically found in local, quiescent elliptical galaxies of the same stellar mass as G1 was already in place by $z \sim 0.8$, consistent with the downsizing scenario. However, to provide more robust evidence that downsizing is the primary cause of the observed difference in the \mbhmstar\ relation, we would need a larger sample of inactive central black holes in elliptical galaxies at $z \sim 0.8$. The \refedit{UMBH} mass measurement presented here opens up a novel avenue for assembling such a sample in the future through the strong-lensing-based detection and measurement of central black holes in Einstein spirals. Favourably, strong-lensing-based measurement of the central black hole mass does not share the same systematics and measurement biases as AGN-based measurements \citep{Restrepo18}. However, selection bias in strong-lensing-based measurements would still be an important factor to account for in such a sample, as strong-lensing galaxies would be biased toward hosting heavier central black holes.


\lensshort\ is the first \new{well-characterised} gravitational lens in its morphological class to exhibit an Einstein spiral. These systems have more than one radial image close to the galaxy centre, probing the central black hole mass and the inner mass-profile distribution in the main deflector galaxy. \new{While such configurations are rare, our HST imaging follow-up of large samples of lenses via the AGEL survey \citep{Barone25} indicates $\mathcal{O}(1\%)$ incidence of Einstein spirals.} Ongoing and near-future large-area sky surveys, such as \textit{Euclid}, the Vera C.~Rubin Observatory's Legacy Survey of Space and Time, and the {Nancy Grace Roman} Space Telescope, are expected to find an order of $10^5$ strong lenses, increasing the currently known sample sizes by two orders of magnitude or more \citep{Collett15, Shajib25}. Thus, many more Einstein spirals are expected to be discovered within this vast number of forthcoming findings\grn{; given the $\mathcal{O}(1\%)$ incidence, possibly $\mathcal{O}(10^3)$ of them, although this is only an order-of-magnitude estimate, as the selection function of the AGEL sample differs from those of these surveys}. 
However, Einstein spirals may be confused with canonical barred spiral galaxies and thus risk being excluded from further follow-up and confirmation. Therefore, we suggest including Einstein spirals as positive examples for machine-learning search algorithms to enable more efficient detection, and that human vetters consider this lensing morphology when scoring lens candidates for follow-up.





%
%


\section{Methods}\label{sec:methods}

\subsection{Assumption on cosmology and uncertainty level definition}

In this work, we assume the standard flat $\Lambda$ cold dark matter model with $H_0 = 70$ km s$^{-1}$ Mpc$^{-1}$ and $\Omega_{\rm m} = 0.3$. We use this cosmological model to convert measured redshifts to lookback times and observed angular sizes to physical distances. \refedit{For reference, a 1\arcsecmath\ angular size translates to the physical sizes 7.68 and 8.14 kiloparsecs for the redshifts $\zdef = \zlens$ and $\zsrc = \zsource$, respectively.} All the uncertainties provided in this paper are 1$\sigma$ uncertainties. The uncertainties extracted from a model posterior of a Bayesian inference are derived from the 16th and 84th percentiles of the 1D marginalised posterior, with the point estimate being the median.

\subsection{Datasets} \label{sec:datasets}

Here we describe the HST imaging data and the Keck Observatory spectroscopic data for \lensshort.

\subsubsection{{Hubble} Space Telescope imaging}\label{sec:hst_imaging}

As part of the AGEL observing campaign, we obtained WFC3 imaging through HST Snapshot program 16773 (PI Glazebrook). Imaging in the F140W (IR channel) filter closely traces the stellar distribution, while the F200LP (UVIS channel) reveals compact star-forming regions in the lensed arcs (\figref{fig:hst_image}). We optimised the observing strategy using \textsc{LensingETC} \citep{Shajib22} to obtain three IR exposures totalling 597.7 s and two UVIS exposures totalling 600 s. We reduced and combined these multiple exposures in each channel using the standard reduction pipeline \textsc{AstroDrizzle} \citep{Avila15}. The final drizzled images have a pixel scale of 0.08\arcsecmath\ in F140W and 0.05\arcsecmath\ in F200LP.

To forward-model the \hst\ images, we used the point spread function (PSF) reconstructed from stars within each filter's field of view using the software package \textsc{starred} \citep{Michalewicz23}. \refedit{We used 13 and 14 stars in the F140W and F200LP filters, respectively, that had no nearby objects, artefacts, or saturated pixels within their cutouts. The full widths at half maximum (FWHM) of the reconstructed PSFs are $0.197 \pm 0.003\arcsec$ ($1.51\pm 0.02$ kiloparsecs at $\zdef = \zlens$) and $0.116 \pm 0.002\arcsec$ ($0.89 \pm 0.02$ kiloparsecs at $\zdef = \zlens$) in the F140W and F200LP filters, respectively. We estimated these uncertainties using the jackknife method by reconstructing multiple PSFs, leaving one used star out at a time. Although these estimated FWHM values are $\sim$53\% and $\sim$73\% larger than their corresponding mid-range values given in the HST WFC3 Instrument Handbook (\url{https://hst-docs.stsci.edu/wfc3ihb}), these larger values are expected in practice due to a combined effect of drizzling, integrating across the large bandpasses of the wide filters used, and numerical estimation of the FWHM from a pixelated PSF. To check the impact of PSF uncertainty, we optimised a lens model in which the baseline PSFs in each filter were replaced with a larger PSF. We chose these replacement PSFs from the corresponding jackknife realisations to have FWHMs larger by $\gtrsim1\sigma$ compared to the baseline values. The UMBH mass changes only within the numerical uncertainty of the sampling process, indicating that PSF uncertainty has negligible impact on the measured UMBH mass.}

\subsubsection{Near-infrared and optical spectroscopy with Keck}\label{sec:keck_spectra}

\begin{figure}
    \includegraphics[width=\textwidth]{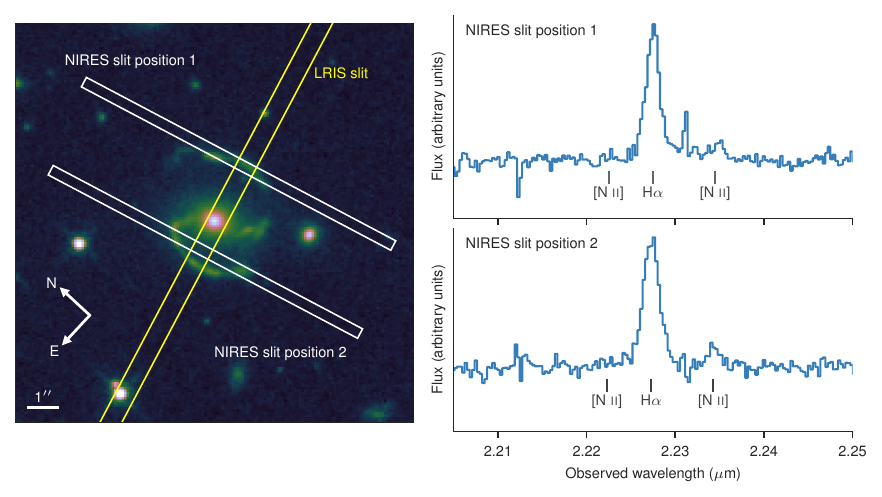}
    \caption{\label{fig:slit_positions} 
    \textbf{Keck spectroscopy on the deflector and arcs.} The spectroscopic data confirm the system as a strong gravitational lens. The positions of the NIRES and LRIS slits are overlaid on the HST imaging (F140W filter) in the left-hand panel. The arcs show multiple emission lines at $\zsrc=\zsource$ in the NIRES spectra (white slit positions). The right-hand panels show the strong H$\alpha$ emission lines observed in both NIRES slits with matching redshifts. The central galaxy is confirmed to be a foreground galaxy at $\zdef = \zlens$ from the LRIS spectra (yellow slit); a portion of the LRIS spectra is illustrated in \figref{fig:velocity_dispersion}.
    }
\end{figure}

Using the Near-Infrared Echellette Spectrometer (NIRES) on the Keck Observatory \citep{Wilson04}, we measure the redshifts of the two arcs resembling `spiral arms' on either side of the central deflector (Fig.~\ref{fig:slit_positions}).  We obtained NIRES observations on 12 January 2022, spanning 0.9--2.45 $\mu$m with a spectral resolution of $R \sim 2700$. The NIRES observing program, data reduction, and analysis are detailed in \refcite{Tran22, Barone25}.  The reduced 1D spectra show prominent emission lines, including H$\alpha$ and [N~{\sc ii}]~$\lambda\lambda$6548, 6584, used to confirm the source redshift of $\zsrc = \zsource$ for both tangential arcs.

%

\begin{figure}
    \centering
    \includegraphics[width=0.8\textwidth]{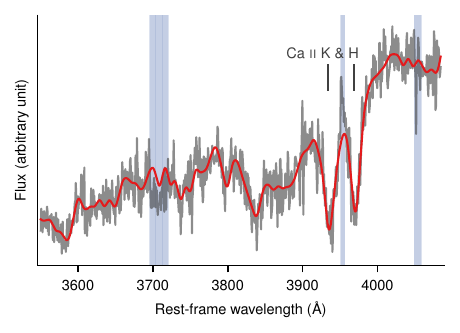}
    \caption{\label{fig:velocity_dispersion}
    \textbf{Velocity dispersion of the central deflector.} Keck LRIS spectroscopy confirms the deflector redshift of $\zdef=\zlens$ and the spectrum (grey) includes strong absorption by  Ca \textsc{ii} H \& K that we use to measure the deflector's velocity dispersion.  The best-fit pPXF model (red) corresponds to a velocity dispersion of $\vdisp$ \kmps. The shaded regions indicate wavelength regions excluded from the fit that show residual artefacts after subtracting the sky background, i.e., absorption or emission features from Earth's atmosphere.
    }
\end{figure}

We used the Keck Low-Resolution Imaging Spectrometer (LRIS) \citep{Oke95} to obtain optical slit spectroscopy of the deflector galaxy and sources on 20 January 2023. The LRIS spectra are split into blue and red arms covering wavelength ranges of 3040--5630~{\AA} and 5619--10381 \AA, respectively.  With 1\arcsecmath\ wide slits, the spectral resolution for both arms is $R \sim 1000$.  The LRIS spectra show several absorption lines, including Ca \textsc{ii} H \& K, Ca \textsc{i}, the G-band, and H$\beta$, confirming that the deflector has $\zdef=\zlens\pm0.001$.

A key element in determining a robust lens model is including nearby systems that may perturb the mass modelling.  We mapped the objects in the \lensshort\ field using integral-field spectroscopy with the Keck Cosmic Web Imager (KCWI) \citep{Morrissey18}.  We observed on 8 December 2023 for 120 minutes and on 9 February 2024 for 80 minutes, using both the blue and red channels. Individual exposures were 20 minutes for the blue and 5 minutes for the red channels. We reduced and combined the data following the methods described in \cite{Chen2024, Vasan2025}, using sky frames from a nearby offset region and standard star observations taken during the same nights. The KCWI red observations provide the redshift of G2 as \refedit{$z_{\rm G2} = 0.861 \pm 0.001$} based on Ca H \& K lines. The KCWI blue observations show that the perturber galaxy (P) has [O \textsc{ii}] emission corresponding to a redshift of \refedit{$z_{\rm P}=0.4583 \pm 0.0001$}. The KCWI spectra also detect Ly$\alpha$ emission and interstellar absorption lines from all three source components, confirming that they share the same redshift (Vasan G.C.~et al., in preparation). Furthermore, we detect a prominent doubly peaked Ly$\alpha$ profile in the KCWI spectra only at the two image positions, confirming our best-fit lens model's independent prediction that this background source component is doubly imaged.

\subsection{Velocity dispersion measurement}

We measured the velocity dispersion of the deflector galaxy from the LRIS spectra (Fig.~\ref{fig:velocity_dispersion}).  We fit the rest-frame wavelength range of  3550--4085~\AA\ using the \textsc{pPXF} software program \citep{Cappellari08, Cappellari17}. The extraction aperture size is $1\arcsec\times2.344\arcsec$, and the seeing is 0.836\arcsecmath\ (full width at half maximum). We used the `clean' X-shooter stellar template library \citep[DR3;][]{Verro22a} provided by \refcite{Knabel25}. We used a fifth-degree additive polynomial to model the continuum level. The velocity dispersion within the extraction aperture is $\sigma_{\rm ap} = \vdisp$ \kmps, while the velocity dispersion within the half-light radius \refedit{($R_{\rm eff} = \reffkpc$ kiloparsecs or $\reffarcsec\arcsec$)} is $\sigma_{\rm e} = \vsigmae$ \kmps\ after applying the aperture correction from \refcite{Jorgensen95}.

\subsection{Lens modelling} \label{sec:lens_model}

We simultaneously modelled both \hst\ bands (F140W and F200LP) using the lens modelling software package \textsc{lenstronomy}. This is a publicly available\footnote{\url{https://github.com/lenstronomy/lenstronomy}} general-purpose software package for strong lensing \citep{Birrer16, Birrer21b}. 

We constructed the lens model by describing the mass and light distribution of the foreground deflectors and the light distribution of the background source(s) using parametric functions. For the lensing mass distribution, we explicitly modelled the mass distribution of G1, G2, and the perturber P. On top of that, we added a `residual shear' field \citep{Shajib24} to account for additional shear contribution from the line-of-sight structures and any residual angular structure unaccounted for by our simple parametric descriptions of G1, G2, and P's mass. We also added a mass sheet to describe the external convergence ($\kappa_{\rm ext}$), that is, additional (or subtractive) mass contribution from line-of-sight structures relative to the average matter density that sets the background metric. This external convergence is degenerate in lensing-only information (i.e., the imaging data) due to the mass-sheet degeneracy \citep[MSD;][]{Falco85}. \refedit{However, because we impose physical priors on the halo mass and scale radius through the $M$--$c$ relation, we include $\kappa_{\rm ext}$ in our model. Including $\kappa_{\rm ext}$ ensures that the inferred halo mass corresponds to the halo's true physical mass, so that these physical priors are applied consistently. We adopt a simulation-based prior on $\kappa_{\rm ext}$ from \refcite{Tang25}, computed for $\zdef$ and $\zsrc$. In addition, we simultaneously model the dynamics of G1's observed velocity dispersion. The velocity dispersion depends on the absolute mass normalisation, which lensing alone cannot determine, so it breaks the MSD and further constrains $\kappa_{\rm ext}$, beyond the external prior. We describe the dynamical model in \secref{sec:dynamical_model}.}

In our lens model (illustrated in \figref{fig:lens_model}), we implemented {multi-plane raytracing} \citep{Schneider92, Blandford92} to account for the different redshifts of the central deflectors G1 and G2 ($\zdef = \zlens$) and the perturber P ($z_{\rm P} = \zpert$). Since P is in the foreground of G1 and G2, P slightly perturbs their observed positions (by $\theta_{\rm E, P} \approx 0.16\arcsec$ \refedit{as obtained from our model posterior}) due to its lensing effect. In our model, we correct the observed positions of G1 and G2 for this foreground perturbation. 

We obtained the posterior probability density function of the model parameters \refedit{and the Bayesian model evidence through importance nested sampling using the software package \textsc{Nautilus} \citep{Lange23}}. \refedit{The model parameters, their priors, and their marginalised posteriors are listed in \tabref{tab1}.} We estimated the pointing offset (typically around 0.1\arcsecmath) between the two imaging bands and aligned their world coordinate systems (WCS) before starting our model optimisation. Below, we describe our lens-modelling ingredients: the G1 and G2 mass and light profiles, the foreground perturber P's mass and light profile, and the source galaxy's light profile.

\subsubsection{G1 and G2's mass and light profiles} \label{sec:deflector_mass_light}

We described the mass distribution in the central deflector G1 in terms of its dark and baryonic components individually, with the \refedit{central black hole} added as a point mass on top. \newedit{We imposed a log-uniform prior on the \refedit{central black hole} mass as a noninformative prior on its mass scale.} \refedit{In practice, we sample $\log \theta_{\rm E, BH}$ during model optimisation to improve the sampling efficiency from a log-uniform prior.} The dark matter distribution was modelled with an elliptical generalised Navarro--Frenk--White (gNFW) profile \citep{Navarro96, Navarro97, Jing02}, for which the 3D density profile (in the spherical case) is given by
\begin{equation}
    \rho_{\rm DM}(r) = \frac{\rho_{\rm s}}{(r/r_{\rm s})^{\gamma_{\rm in}}(1+r/r_{\rm s})^{3 - \gamma_{\rm in}}}.
\end{equation}
\refedit{We imposed an empirical Gaussian prior on $\gamma_{\rm in}$ $\sim \mathcal{N}(0.737,\ 0.091^2)$, extracted at $\zdef = \zlens$ from the redshift-dependent trend reported by \refcite{Sheu25}}. For lensing computations, we used the projected surface mass density of this profile \citep{Keeton01b} with an elliptical shape, implementing the ellipticity in the surface density (i.e., the convergence). We used the Gaussian decomposition method of \refcite{Shajib19a} to achieve numerical efficiency in the lensing computation. We imposed a $M_{\rm 200}$--$c$ relation prior from \refcite{Diemer19}, \refedit{with a scatter that scales with $M_{\rm 200}$ as given by \refcite{vandenBosch14}.}

\refedit{The baryonic matter distribution is dominated by the stars in massive elliptical galaxies like the one considered in this paper \citep{Young11, Davis19}.} Therefore, we model the baryonic matter distribution to follow the observed light distribution in the IR channel (i.e., the F140W band). Although the S\'ersic profile \citep{Sersic68} is a popular choice for modelling galaxy light distributions, it is computationally prohibitive for lensing computations. Therefore, we used the Chameleon profile instead, which closely approximates the S\'ersic profile by taking the difference between two non-singular isothermal profiles \citep{Dutton11}, \new{and is commonly used in lens modelling \citep[e.g.,][]{Suyu14, Wong17, Shajib20}.} The radial surface density of the Chameleon profile is given by
\begin{equation}
    \Sigma (R) = \frac{\Sigma_0}{1 + q} \left[\frac{1}{\sqrt{R^2 + 4 w_{\rm c}^2 / (1 + q)^2}} - \frac{1}{\sqrt{R^2 + 4 w_{\rm t}^2/(1+q)^2}} \right],
\end{equation}
where $\Sigma_0$ is the normalisation, $q$ is the axis ratio, $w_c$ and $w_t$ are core sizes for the non-singular isothermal components, and $R = \sqrt{x^2 + y^2/q^2}$ is the `elliptical' radius. We imposed a prior on the stellar-to-halo-mass relation for central galaxies at $\zdef = \zlens$ from \refcite{Behroozi19}. We placed the central black hole as a point mass at the centre of the baryonic mass distribution. However, we allowed the centroids of the dark and baryonic matter distributions to be independent \refedit{with independent Gaussian priors $\mathcal{N}(0, [0.026\arcsec]^2)$ on the offsets $\Delta x$ and $\Delta y$ between the two centroids along the two coordinate axes, where $0.026\arcsec$ corresponds to 0.2 kiloparsecs at $\zdef = \zlens$. These priors induce a Rayleigh distribution on the projected offset $r = \sqrt{\Delta x^2 + \Delta y^2}$, which is the projection of the Maxwellian distribution with scale parameter $\sigma = 196$ parsecs that describes the offsets between the stellar and dark matter centroids of galaxies in the EAGLE cold dark matter simulations \citep{Schaller15}.}
 
 We modelled G1's light distribution in the F140W band using the Chameleon light profile, \new{because the stellar mass distribution is tied to the light distribution in this band}. Effectively, we joined all the parameters between the mass Chameleon and light Chameleon profiles, except for the overall normalisations.
As a result, these disjoint normalisations between the mass and light allowed the overall mass-to-light ratio to vary freely. \newedit{We did not allow for a mass-to-light ratio gradient in our model, since it has been found to be negligibly small on average in large samples of lenses ($N_{\rm lens} = 23$--56) \cite{Shajib21, Sheu25}.}
 For the F200LP band, we chose an elliptical S\'ersic profile \grn{with $n_{\rm S\acute{e}rsic} = 4$} to describe the main deflector galaxy's light distribution. \new{Since the light distribution in the F200LP is not tied to the stellar mass distribution, the Chameleon profile is not necessary for the F200LP light distribution. Although a Chameleon profile could fit the F200LP data sufficiently well, we opted for the more commonly used S\'ersic profile for this band.} \new{We kept the centroid of F200LP's S\'ersic profile joint with that of F140W's Chameleon profile, but left the ellipticity parameters independent between the two}. We also let all scale radii for the light profiles vary freely between the two filters, allowing a colour gradient. 
\refedit{In each band, we add a uniform light profile to account for any potentially oversubtracted or residual background levels, following \refcite{Shajib19}.}

We described G2's mass distribution using a singular isothermal ellipsoid (SIE) model. We left G2 outside the modelled image cutout, so we did not describe its light distribution. \refedit{G2's half-light radius is $0.60\pm 0.01\arcsec$, whereas it is $4.92\arcsec$ away from G1 and $2.74\arcsec$ away from the closest lensed image. Therefore, contamination from its light is negligible in our lens modelling, which validates our choice above.} We fixed G2's observed position based on astrometry extracted from a larger \hst\ image cutout. \refedit{We imposed a prior on G2's mass normalisation based on the observed flux ratio between G1 and G2, assuming the same mass-to-light ratio for both galaxies. Specifically, we required the ratio of the projected masses enclosed within each galaxy's half-light radius, $M_{\rm G1}(<R_{\rm eff, G1}) / M_{\rm G2}(<R_{\rm eff, G2})$, to follow a Gaussian prior centred on the measured flux ratio of 6.55 within the same apertures. For G1, the enclosed mass includes both the stellar and dark matter components. We set the standard deviation of this prior to $\sqrt{2} \times 10\%$ of the measured ratio, corresponding to a 10\% flux uncertainty for each galaxy.}

\subsubsection{Foreground perturber's mass and light profile} \label{sec:perturber_mass_light}

We modelled the perturber P's mass with a singular isothermal sphere (SIS) mass distribution and its light with a circular S\'ersic profile, fixing the S\'ersic index to $n_{\rm S\acute{e}rsic} = 4$. We joined the centroids of the SIS and the S\'ersic profiles.

\subsubsection{Source galaxy's light profile} \label{sec:source_light}

We modelled the source light distribution with three components, because the lensed arcs appear to be grouped in three sets of canonical lens image configurations: two sets of `fold' configurations and one `double' configuration. Therefore, these three components do not share the same centroid, so we defined them separately in our parametric source description. We modelled each component using a shapelet basis, i.e., 2D Gauss--Hermite polynomials \citep{Refregier03, Birrer15}. \refedit{The number of shapelet functions in a basis set is $(n_{\max} + 1)(n_{\max} + 2)/2$, where $n_{\max}$ is the maximum polynomial order. We chose the $n_{\max}$ values for the three components in each filter by minimising the Bayesian information criterion (BIC) \citep{Schwarz78}, which balances goodness of fit against the number of free parameters. The BIC-preferred values are $n_{\max} = 6$, 8, and 8 for the three components in the F140W filter, and $n_{\max} = 6$, 9, and 10 in the F200LP filter, corresponding to 28, 45, and 45 shapelet functions in F140W and 28, 55, and 66 in F200LP.} We joined the centroids of the corresponding shapelet sets between the two filters, but left the shapelet scale parameter (which is common within a basis set by definition) \refedit{and $n_{\max}$} independent between the filters. We placed all three source components on the same source plane at $\zsrc = \zsource$.

\begin{table}[h]
\footnotesize
\renewcommand{\arraystretch}{0.9}\setlength{\aboverulesep}{0.2ex}\setlength{\belowrulesep}{0.3ex}
\caption{Lens model parameters\grn{,} their priors\grn{, and their marginalised posteriors (median and 68\% credible interval)}.}\label{tab1}%
\begin{tabular}{@{}llll@{}}
\toprule
Parameter & Description & Prior & \grn{Posterior}\\
\midrule
\multicolumn{4}{l}{\textit{G1's dark matter halo (gNFW)}} \\
$r_{\rm s}$                  & Scale radius                          & $\mathcal{U}(2\arcsec, 20\arcsec)$ & \grn{$6.10_{-0.39}^{+0.46}\arcsec$} \\
$\alpha_{r_{\rm s}}$         & Deflection angle at $r_s$                  & $\mathcal{U}(0.5\arcsec, 15\arcsec)$ & \grn{$3.06_{-0.16}^{+0.18}\arcsec$} \\
$e_{1, \rm dm}$                  & Ellipticity modulus 1               & $\mathcal{U}(-0.3, 0.3)$ & \grn{$-0.0241_{-0.0020}^{+0.0022}$} \\
$e_{2, \rm dm}$                  & Ellipticity modulus 2              & $\mathcal{U}(-0.3, 0.3)$ & \grn{$0.0713_{-0.0037}^{+0.0036}$} \\
$x_{0, \rm dm}$                  & RA offset                         & see text & \grn{$0.3730 \pm 0.0055\arcsec$} \\
$y_{0, \rm dm}$                  & Dec offset                                                  & see text & \grn{$0.1633 \pm 0.0076\arcsec$} \\
$\gamma_{\rm in}$      & Inner logarithmic slope                & $\mathcal{N}(0.737, 0.091^2)$ within $[0, 1.5]$ & \grn{$0.127 \pm 0.044$} \\
\midrule
\multicolumn{4}{l}{\textit{G1's stellar mass (light-traces-mass profile)}} \\
$\alpha_1$             & Deflection angle at $1\arcsec$         & $\mathcal{U}(0\arcsec, 2\arcsec)$ & \grn{$0.596_{-0.030}^{+0.029}\arcsec$} \\
\midrule
\multicolumn{4}{l}{\textit{Residual shear}} \\
$\gamma_1$             & Shear component 1                          & $\mathcal{U}(-0.15, 0.15)$ & \grn{$-0.0057_{-0.0018}^{+0.0016}$} \\
$\gamma_2$             & Shear component 2                          & $\mathcal{U}(-0.15, 0.15)$ & \grn{$-0.0270_{-0.0049}^{+0.0051}$} \\
\midrule
\multicolumn{4}{l}{\textit{\refedit{Central black hole} (point mass)}} \\
$\log_{10}\theta_{\rm E,BH}$ & Einstein radius & $\mathcal{U}(-3.2, -0.3)$ & \grn{$-0.615_{-0.079}^{+0.059}$} \\
\midrule
\multicolumn{4}{l}{\textit{P's mass (SIS)}} \\
$\theta_{\rm E,P}$     & Einstein radius             & $\mathcal{U}(0.07\arcsec, 0.3\arcsec)$ & \grn{$0.1597 \pm 0.0041\arcsec$} \\
\midrule
\multicolumn{4}{l}{\textit{G2's mass (SIE)}} \\
$\theta_{\rm E,G2}$     & Einstein radius             & flux-ratio prior in $[0.1\arcsec, 0.7\arcsec]$ & \grn{$0.540 \pm 0.017\arcsec$} \\
\midrule
\multicolumn{4}{l}{\textit{External convergence}} \\
$\kappa_{\rm ext}$ & External convergence   & Prior from \citep{Tang25} & \grn{$0.014_{-0.041}^{+0.070}$} \\
\midrule
\multicolumn{4}{l}{\textit{Source light component 1 (shapelets)}} \\
$x_{\rm S1}$               & Centroid, $x$                  & $\mathcal{U}(-0.70\arcsec, -0.27\arcsec)$ & \grn{$-0.3950_{-0.0034}^{+0.0033}\arcsec$} \\
$y_{\rm S1}$               & Centroid, $y$                  & $\mathcal{U}(-1.9\arcsec, -1.5\arcsec)$ & \grn{$-1.6039_{-0.0026}^{+0.0025}\arcsec$} \\
$\beta_{\rm S1, F140W}$           & Shapelet scale, F140W                       & $\mathcal{U}(0\arcsec, 0.1\arcsec)$ & \grn{$0.0342 \pm 0.0014\arcsec$} \\
$\beta_{\rm S1, F200LP}$           & Shapelet scale, F200LP                       & $\mathcal{U}(0\arcsec, 0.1\arcsec)$ & \grn{$0.0330_{-0.0014}^{+0.0013}\arcsec$} \\
\multicolumn{4}{l}{\textit{Source light component 2 (shapelets)}} \\
$x_{\rm S2}$               & Centroid, $x$                  & $\mathcal{U}(1.16\arcsec, 1.36\arcsec)$ & \grn{$1.2410_{-0.0063}^{+0.0075}\arcsec$} \\
$y_{\rm S2}$               & Centroid, $y$                  & $\mathcal{U}(0.89\arcsec, 1.29\arcsec)$ & \grn{$1.0364_{-0.0089}^{+0.0083}\arcsec$} \\
$\beta_{\rm S2, F140W}$           & Shapelet scale, F140W                       & $\mathcal{U}(0\arcsec, 0.3\arcsec)$ & \grn{$0.0707_{-0.0030}^{+0.0031}\arcsec$} \\
$\beta_{\rm S2, F200LP}$           & Shapelet scale, F200LP                       & $\mathcal{U}(0\arcsec, 0.1\arcsec)$ & \grn{$0.0562 \pm 0.0023\arcsec$} \\
\multicolumn{4}{l}{\textit{Source light component 3 (shapelets)}} \\
$x_{\rm S3}$               & Centroid, $x$                  & $\mathcal{U}(-4.0\arcsec, 0.0\arcsec)$ & \grn{$-1.397_{-0.050}^{+0.045}\arcsec$} \\
$y_{\rm S3}$               & Centroid, $y$                  & $\mathcal{U}(2.85\arcsec, 3.7\arcsec)$ & \grn{$3.057_{-0.016}^{+0.046}\arcsec$} \\
$\beta_{\rm S3, F140W}$           & Shapelet scale, F140W                       & $\mathcal{U}(0\arcsec, 0.3\arcsec)$ & \grn{$0.1768_{-0.0088}^{+0.0091}\arcsec$} \\
$\beta_{\rm S3, F200LP}$           & Shapelet scale, F200LP                       & $\mathcal{U}(0\arcsec, 0.3\arcsec)$ & \grn{$0.1114_{-0.0051}^{+0.0056}\arcsec$} \\
\midrule
\multicolumn{4}{l}{\textit{G1's light in the F140W filter (Chameleon profile)}} \\
$w_{\rm c}$                  & Core radius                                 & $\mathcal{U}(0\arcsec, 0.1\arcsec)$ & \grn{$<0.0024\arcsec$ (95\%)} \\
$w_{\rm t}$                  & Truncation radius                          & $\mathcal{U}(0.7\arcsec, 1.5\arcsec)$ & \grn{$1.139_{-0.013}^{+0.014}\arcsec$} \\
$e_{1, \rm G1}$                  & Ellipticity modulus 1               & $\mathcal{U}(-0.15, 0.05)$ & \grn{$-0.0543_{-0.0028}^{+0.0030}$} \\
$e_{2, \rm G1}$                  & Ellipticity modulus 2               & $\mathcal{U}(0.04, 0.24)$ & \grn{$0.1115 \pm 0.0034$} \\
$x_{\rm 0, G1}$                  & RA offset                               & $\mathcal{U}(0.3\arcsec, 0.4\arcsec)$ & \grn{$0.35257_{-0.00087}^{+0.00079}\arcsec$} \\
$y_{\rm 0, G1}$                  & Dec offset                              & $\mathcal{U}(-0.05\arcsec, 0.05\arcsec)$ & \grn{$-0.04001_{-0.00095}^{+0.00096}\arcsec$} \\
\midrule
\multicolumn{4}{l}{\textit{G1's light in the F200LP filter (S\'ersic profile, $n_{\rm S\acute{e}rsic} = 4$)}} \\
$R_{\rm S\acute{e}rsic}$ & S\'ersic radius                           & $\mathcal{U}(1.5\arcsec, 2.5\arcsec)$ & \grn{$1.660_{-0.051}^{+0.053}\arcsec$} \\
$e_1$                  & Ellipticity modulus 1                     & $\mathcal{U}(-0.15, 0.015)$ & \grn{$-0.0388_{-0.0097}^{+0.0095}$} \\
$e_2$                  & Ellipticity modulus 2                     & $\mathcal{U}(0.06, 0.3)$ & \grn{$0.111 \pm 0.010$} \\
\midrule
\multicolumn{4}{l}{\textit{P's light in both filters (circular S\'ersic profile, $n_{\rm S\acute{e}rsic} = 4$)}} \\
$R_{\rm S\acute{e}rsic}$ & S\'ersic radius                           & $\mathcal{U}(0.01\arcsec, 1.0\arcsec)$ & \grn{$0.191_{-0.036}^{+0.034}\arcsec$} \\
$x_{0, \rm P}$                  & RA offset                               & $\mathcal{U}(-2.3\arcsec, -2.2\arcsec)$ & \grn{$-2.26212_{-0.00013}^{+0.00017}\arcsec$} \\
$y_{0, \rm P}$                  & Dec offset                               & $\mathcal{U}(0.3\arcsec, 0.4\arcsec)$ & \grn{$0.33680_{-0.00012}^{+0.00017}\arcsec$} \\
\botrule
\end{tabular}
\end{table}

\subsection{Computation of velocity dispersion}\label{sec:dynamical_model}

We compute the model-predicted velocity dispersion, which enters the joint likelihood together with the lens imaging data. We performed this computation in the spherical regime, as the prediction from axisymmetric modelling would only differ by $\lesssim$1\% (for isotropic stellar orbits, $q_{\rm light} = 0.863\pm0.001$, and averaged over oblate and prolate cases of axisymmetry) \citep{Huang25}, which is negligible given our measurement uncertainty on the velocity dispersion. In the spherical regime and isotropic stellar orbits, the line-of-sight velocity dispersion is given by
\begin{equation}
	\sigma^2_{\rm los} (R) = \frac{2G}{I(R)} \int_{R}^{\infty} \frac{l(r) M(r)}{r^2} \sqrt{ r^2 - R^2 } \, \mathrm{d}r,
\end{equation}
where $G$ is the gravitational constant, $I(R)$ is the surface brightness profile, $l(r)$ is the 3D luminosity density profile that is a deprojection of $I(R)$, and $M(r)$ is the 3D enclosed mass \citep{Mamon05}. The light profile $I(R)$ (and similarly, the corresponding baryonic mass component) in our model can be analytically deprojected to $l(r)$, as the Chameleon profile is composed of non-singular isothermal profiles. Since the dark matter component was defined in 3D, we can compute $M(r)$ without requiring any numerical deprojection. We assumed isotropic stellar orbits, which is observed to be typical in local elliptical galaxies \citep{Cappellari07}. Fixing the stellar anisotropy is justified, as shifting the anisotropy parameter to the observed extremes in local ellipticals (i.e., for $\pm0.3$ in the anisotropy parameter $\beta$ \citep{Shajib23}) would change the predicted velocity dispersion by $\lesssim$3.5\%, which is subdominant compared to the 8.4\% uncertainty level in the measurement. The prediction for the observed seeing-convolved and aperture-integrated velocity dispersion is
\begin{equation}
	\sigma_{\rm ap}^2 = \frac{\int_{\rm ap} \left[ I(R) \sigma^2_{\rm los}(R)\right] \otimes S\ \mathrm{d}x\mathrm{d}y } {\int_{\rm ap} I(R) \otimes S\ \mathrm{d}x\mathrm{d}y }, 
\end{equation}
where $\int_{\rm ap}$ denotes integration over the rectangular aperture, and the $\otimes$ symbol denotes the convolution with seeing $S$. \refedit{We performed this computation using the \textsc{GalKin} module of \textsc{lenstronomy}.}

\subsection{Validation of the lens model posterior} \label{sec:validation}

Here, we provide several consistency checks of our best-fit lensing mass model. We fit our lens model to the pixel noise level in the imaging data, as shown by the normalised residuals in \figref{fig:lens_model}. \figref{fig:corner_plot} illustrates the posterior probability distributions of several key mass model parameters and derived quantities.

%


\subsubsection{Sensitivity of the black hole mass}

\begin{figure}
    \centering
    \includegraphics[width=\textwidth]{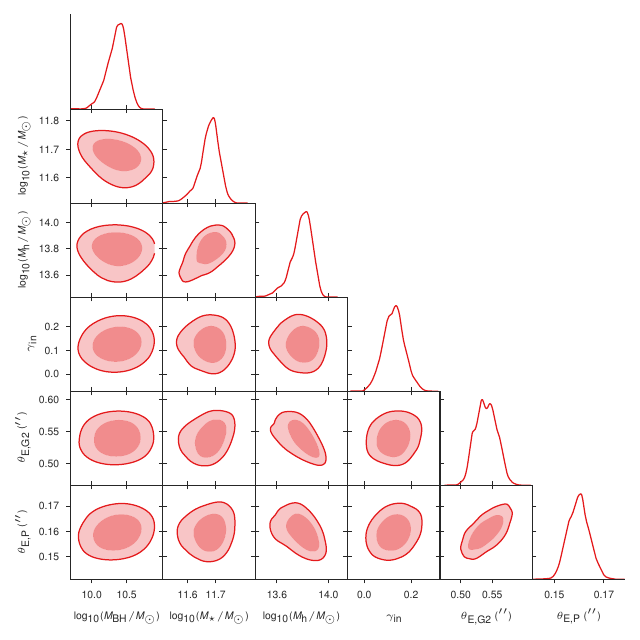}
    \caption{\label{fig:corner_plot}
    \textbf{Posterior distributions of several model parameters and mass quantities.} The plotted parameters are the black hole mass $M_{\rm BH}$, the stellar mass $M_{\star}$, the halo mass $M_{\rm h}$, the dark halo's inner slope $\gamma_{\rm in}$, the Einstein radius $\theta_{\rm E, G2}$ of G2, and the Einstein radius $\theta_{\rm E, P}$ of the perturber P. The central black hole mass is weakly degenerate \refedit{(Pearson $r=-0.34$)} with the stellar mass but is independent of other mass parameters.
    }
\end{figure}

\begin{figure}
    \centering
    \includegraphics[width=\textwidth]{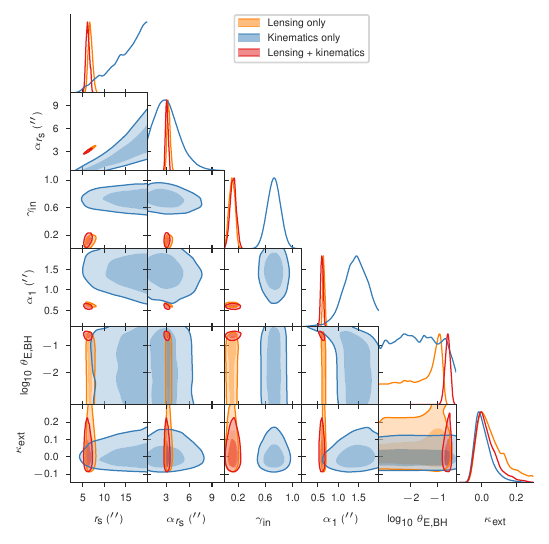}
    \caption{\label{fig:mass_model_comparison}
	\refedit{\textbf{Constraints from lens imaging and velocity dispersion.} Marginalised posterior distributions from the lens imaging data only (orange), the stellar velocity dispersion only (blue), and the two combined (red). Each run uses the same mass model and priors. The plotted parameters are the scale radius $r_{\rm s}$ of the dark matter halo, the deflection angle $\alpha_{r_{\rm s}}$ at the scale radius, the halo's inner logarithmic slope $\gamma_{\rm in}$, the normalisation $\alpha_1$ of the stellar mass distribution, the UMBH's Einstein radius $\theta_{\rm E, BH}$, and the external convergence $\kappa_{\rm ext}$. The contours enclose the 68\% and 95\% credible regions. \grn{Velocity dispersion alone does not constrain $\gamma_{\rm in}$, so its posterior from velocity dispersion alone follows the prior.} The lens imaging data alone place only an upper limit on $\theta_{\rm E, BH}$. However, the lens imaging and the velocity dispersion each favour a different combination of $\alpha_1$ and $\theta_{\rm E, BH}$, so combining them yields both upper and lower limits on the UMBH mass.}
}
\end{figure}

\refedit{Our UMBH mass is constrained by combining the lens imaging data with the stellar velocity dispersion of G1, given our physically motivated mass model and associated priors. The innermost lensed image extends up to 1.8 kiloparsecs ($0.24\arcsec$) from the lens galaxy centre, providing local sensitivity to the central mass distribution. The measured UMBH's dynamical sphere of influence has a radius of $GM_{\rm BH}/\sigma_{\rm e}^2 \approx 0.9$ kiloparsecs ($0.11\arcsec$; here, $G$ is the gravitational constant), which lies within the innermost image. In terms of lensing sensitivity, the Einstein radius of the UMBH is $0.24\arcsec$, and the deflection angle imparted by the black hole at $0.24\arcsec$ is thus $0.24\arcsec$, which is larger than the PSF FWHM in the F140W filter ($0.197\arcsec$) and about twice that in the F200LP filter ($0.116\arcsec$). Thus, the data can resolve the deflection angle imparted by the UMBH. However, the lens imaging data alone provide only an upper limit on the UMBH mass (\figref{fig:mass_model_comparison}). In contrast, the lens imaging and the velocity dispersion each constrain a different combination of the stellar mass normalisation and the UMBH mass. Together, they break this degeneracy and yield both upper and lower limits on the UMBH mass, leaving only a weak residual anticorrelation between the UMBH and stellar masses (Pearson $r = -0.34$; \figref{fig:corner_plot}).}

\grn{In principle, an unresolved nuclear star cluster (NSC) could also contribute to the central point-like mass. However, the NSC mass expected from extrapolating the scaling relations is $\sim$$10^8$--$10^9\,M_\odot$, more than an order of magnitude below our measured UMBH mass, and the occupation fraction of NSCs declines in galaxies with stellar masses above $\sim$$10^9\,M_\odot$, potentially owing to their disruption by coalescing SMBHs in mergers \citep{Neumayer20}. Moreover, assuming G1's overall stellar mass-to-light ratio, an NSC massive enough to mimic the UMBH would contribute $\sim$4\% of G1's total light within a single unresolved source, producing a flux excess in the central resolution element.} No such excess is present in the residuals of our lens model (\figref{fig:lens_model}).

\subsubsection{Robustness of the UMBH mass to modelling choices}

\refedit{We tested the robustness of the inferred UMBH mass against several alternative mass models, summarised in \tabref{tab:model_variations}. First, we gave the mass distribution additional angular freedom by including an $m=3$ or an $m=4$ multipole perturbation, since allowing such additional angular freedom has been found to impact other science applications of galaxy-scale strong lenses, such as dark matter substructure detection or the Hubble constant measurement \citep[e.g.,][]{ORiordan24, AlZaif26}. Although both give larger UMBH masses, $\log_{10}(M_{\rm BH}/\msol) = 10.43_{-0.13}^{+0.11}$ for $m=3$ and $10.55_{-0.10}^{+0.09}$ for $m=4$, these are statistically consistent with the baseline value of $10.36_{-0.15}^{+0.12}$, at $0.4\sigma$ and $1.2\sigma$, respectively. Additionally, the Bayesian model evidence prefers both models over the baseline ($\Delta \ln \mathcal{Z} = 13.2$ and 25.4, respectively). We nevertheless keep the model without multipoles as our baseline, since we expect the model evidence for multipoles to be formally higher when the source is extended and has complex structure, because the extra angular degrees of freedom can absorb residuals unrelated to the central mass distribution. Second, we replaced the gNFW dark-matter halo with an NFW profile, which yields $\log_{10}(M_{\rm BH}/\msol) = 10.58_{-0.09}^{+0.07}$. Third, we fixed the dark-matter halo centroid to that of the stellar mass distribution, which yields $\log_{10}(M_{\rm BH}/\msol) = 10.77_{-0.05}^{+0.06}$. Both of these models are strongly disfavoured by the evidence relative to the baseline ($\Delta \ln \mathcal{Z} = -120$ and $-740$, respectively). In all of these variations, the UMBH mass is equal to or larger than our baseline estimate. Our baseline measurement with bounded limits on both ends is therefore robust, and if anything conservative, against these modelling choices.}
 
 \begin{table}
\centering
\caption{\label{tab:model_variations}
\refedit{UMBH mass and Bayesian evidence for variations of the baseline mass model. $\Delta N$ is the number of free parameters relative to the baseline model, which has 38. $\Delta \ln \mathcal{Z}$ is the natural-log evidence relative to the baseline model; its numerical uncertainty is $\lesssim 0.1$. The UMBH masses are medians with 68\% credible intervals. For the NFW model, the uniform prior on $r_{\rm s}$ was extended from $[2\arcsec, 20\arcsec]$ to $[2\arcsec, 60\arcsec]$ because the posterior lies above $20\arcsec$. Its evidence is corrected by $\ln(58/18) = 1.17$ to the prior density of the baseline model.}}
\begin{tabular}{lccc}
\hline
Model & $\Delta N$ & $\log_{10}(M_{\rm BH}/\msol)$ & $\Delta \ln \mathcal{Z}$ \\
\hline
Baseline (gNFW halo, free halo centroid) & $\phantom{-}$0 & $10.36_{-0.15}^{+0.12}$ & 0 \\
Baseline $+$ $m=3$ multipole & $+2$ & $10.43_{-0.13}^{+0.11}$ & $+13.2$ \\
Baseline $+$ $m=4$ multipole & $+2$ & $10.55_{-0.10}^{+0.09}$ & $+25.4$ \\
NFW halo ($\gamma_{\rm in} = 1$) & $-1$ & $10.58_{-0.09}^{+0.07}$ & $-119.9$ \\
Halo centroid fixed to stellar centroid & $-2$ & $10.77_{-0.05}^{+0.06}$ & $-739.7$ \\
\hline
\end{tabular}
\end{table}
 
\subsubsection{Stellar and halo masses}

The lens model posterior provides a total halo mass {$\log_{10} (M_{\rm h}/\msol) = \mhaloval$}, placing it in the group-scale halo regime. The total stellar mass \new{obtained} from the lens model posterior is {$\log_{10} (M_\star / \msol) = \mstarval$}. \new{These values are obtained by integrating the mass profiles out to a radius much larger than the Einstein radius of the system ($R_{200}$ for the halo mass and 0.3$R_{200}$ for the stellar mass), whereas strong lensing provides robust constraints on the total projected mass only up to the Einstein radius. Because the quoted halo and stellar masses depend strongly on this extrapolation, their associated uncertainties are likely underestimated. We provide the lens-model-predicted stellar and halo masses for validation only, as shown below by comparing the lens-model-predicted stellar mass with a measurement based on the spectral energy distribution (SED). We advise caution when using the above total masses, or their associated uncertainties, in any scientific analysis.} \new{However, robust estimates of the stellar and dark matter masses can be constrained within apertures smaller than or equal to the Einstein radius. The projected stellar masses ($\log_{10} M_{\star} / M_{\odot}$) within 5 kiloparsecs, $R_{\rm eff} = \reffkpc$ kiloparsecs, and $R_{\rm E} = \thetaekpc$ kiloparsecs are ${11.27_{-0.04}^{+0.03}}$, ${11.32_{-0.04}^{+0.03}}$, ${11.53_{-0.04}^{+0.03}}$, respectively. The projected halo masses ($\log_{10} M_{\rm h} / M_{\odot}$) within the same apertures are ${11.19_{-0.03}^{+0.02}}$, ${11.33_{-0.03}^{+0.02}}$, ${12.11_{-0.03}^{+0.02}}$, respectively.}

\refedit{To validate the lens-model-predicted stellar mass, we independently measured it from the SED \new{using photometry in the F140W and F200LP filters} \citep{McGaugh14}}. The AB magnitudes of G1 from the \hst\ imaging are $18.9 \pm 0.1$ in F140W and $22.7 \pm 0.3$ in F200LP. \new{To obtain the total flux values,} we avoided contamination from the lensed images by integrating the fitted light profiles in our lens-model posterior. Here, the total uncertainties on the magnitudes include systematic uncertainties as estimated by \refcite{Shajib19}. We used the Bayesian Analysis of Galaxies for Physical Inference and Parameter EStimation (\new{BAGPIPES}) software package \citep{Carnall18} to estimate the SED-based stellar mass as $\log_{10} (\tilde{M_\star} / \msol) = 11.76 \pm \new{0.15 \ ({\rm statistical}) \pm \ 0.30 \ (\rm{systematic})}$, \new{with the specified systematic error accounting for uncertainties in star formation history and quenching timescales, age-metallicity degeneracy, and the initial mass function (IMF) \citep{ vanDokkum11, Conroy13, Lower20}. This SED-based value agrees well with the lens-model-based estimate (within {0.24}$\sigma$).} We adopted a double-power-law star formation history to ensure unbiased recovery of mass assembly and quenching timescales \citep{Carnall18}. The modelling utilised the 2016 revised BC03 stellar population models \citep{Bruzual03, Chevallard16} built on the MILES empirical library \citep{Sanchez-Blazquez06} and assumed a Kroupa IMF \citep{Kroupa01}. We adopted the dust attenuation law from \refcite{Charlot00} and associated priors following \refcite{Kaushal24}. We optimised the model using the Nautilus nested sampling code \citep{Lange23}.

\subsubsection{Radial profile of the mass distribution}

\begin{figure}
    \centering
    \includegraphics[width=0.8\textwidth]{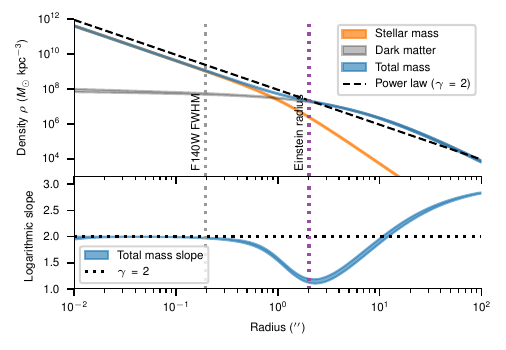}
    \caption{\label{fig:total_profile}
    \refedit{\textbf{Radial profile of the mass distribution in \lensshort.} In the top panel, the orange shaded region shows the 16th and 84th percentile range of the stellar mass density profile $\rho(r)$ as a function of the three-dimensional radius $r$, the grey shaded region shows the same for the dark matter density profile, and the blue shaded region shows the combined one. For comparison, the density profile of an isothermal profile (i.e., a power law with logarithmic slope $\gamma = 2$) with the same Einstein radius as G1 is shown as a black dashed line. The Einstein radius of G1 is marked with a vertical, dotted, purple line. The PSF FWHM in the F140W filter, from which the stellar mass distribution is constrained, is marked with a vertical dotted grey line. The bottom panel shows the logarithmic slope $\gamma(r) = -\mathrm{d}\log \rho / \mathrm{d}\log r$ of the total density profile in the blue shaded region. The total profile has a shallow slope ($\gamma \approx 1.2$) near and around the Einstein radius, facilitating the observed radial images. 
    }
    }
\end{figure}

\refedit{\figref{fig:total_profile} illustrates the constrained mass density profile of G1. The logarithmic slope $\gamma(r) = -\mathrm{d} \log \rho / \mathrm{d} \log r \approx 1.2$ is shallower than isothermal (i.e., $\gamma = 2$) around the Einstein radius $\theta_{\rm E} = \thetaearcsec\arcsec$ ($\thetaekpc$ kiloparsecs), allowing for radial images. Closer to the centre, the profile steepens toward the isothermal slope because stellar mass dominates, and we observe no large stellar core. Hence, we can exclude an artificial stellar core as the reason for the large black hole mass. Indeed, we observe no correlation between the core radius parameter of the Chameleon mass profile and the black hole mass (Pearson $r$-coefficient is \grn{$\sim$0.11}).}

%

\subsubsection{Offset between galaxy and halo centroids}

About 30--40\% of central galaxies in G1's halo mass regime show an offset from the halo centroid, potentially due to dynamical non-equilibrium \citep{vandenBosch05, Skibba11, Lange18, DePropris21}. Because G2's presence in G1's host halo may drive such a non-equilibrium, we allowed G1's dark matter halo to be offset from its light (i.e., baryonic) centroid.  Indeed, we constrain an offset of $\lightoffset$ kiloparsecs in the dark matter halo from G1's position. Larger offsets were previously observed in lensing systems with two merging deflector galaxies \citep{Shu16, Adnan25}. Our result is consistent with simulation predictions (offsets $\lesssim$2 kiloparsecs) based on cold dark matter theory \citep{Kim17, Harvey17}.



\backmatter

\bmhead{Data availability}
\grn{The HST imaging data are publicly available from the Mikulski Archive for Space Telescopes (MAST) under programme 16773. The Keck/LRIS spectra will be available from the Keck Observatory Archive after the proprietary period; until then, they are available from the corresponding author upon request. The reduced HST image cutouts, the reconstructed PSFs, and the LRIS spectrum of G1 used in this work are available at \url{https://github.com/ajshajib/einstein-spiral-umbh}.}

\bmhead{Code availability}
\grn{The lens modelling was performed with the publicly available software packages \textsc{lenstronomy} (\url{https://github.com/lenstronomy/lenstronomy}) and \textsc{Nautilus} (\url{https://github.com/johannesulf/nautilus}). The custom scripts and notebooks used to perform the analysis and produce the figures are available at \url{https://github.com/ajshajib/einstein-spiral-umbh}.}

\bmhead{Acknowledgements}

We thank Duncan Farrah for providing us with the data points from \refcite{Farrah25} for \figref{fig:mbh_mstar}, and Joshua Frieman and Tommaso Treu for discussions and comments. NASA provided support for this work through the NASA Hubble Fellowship grant HST-HF2-51492 awarded to A.J.S.~by the Space Telescope Science Institute (STScI), which is operated by the Association of Universities for Research in Astronomy, Inc., for NASA, under contract NAS5-26555. A.J.S.~was also supported by STScI grant JWST-GO-2794. STScI supported A.J.S.~and H.S.~under grant HST-SNAP-16773. NASA supported K.V.G.C.~through the STScI grants JWST-GO-04265 and JWST-GO-03777. G.G.K., K.-V.H.T., K.G., N.S., and T.M.B.~acknowledge support from the Australian Research Council Centre of Excellence for All Sky Astrophysics in 3 Dimensions (ASTRO 3D), through project number CE170100013. K.G., G.F.L., and T.M.B.~acknowledge support via the Australian Research Council Discovery Project DP230101775. T.J.~gratefully acknowledges support from the National Science Foundation through grant AST-2108515, NASA through grant HST-GO-16773, the Gordon and Betty Moore Foundation through Grant GBMF8549, and a Chancellor's Fellowship. Y.C.~is supported by the Direct Grant for Research (C0010-4053720) from the Faculty of Science, the Chinese University of Hong Kong. Some of the data presented here were obtained at Keck Observatory, a private 501(c)3 non-profit organisation operated as a scientific partnership among the California Institute of Technology, the University of California, and the National Aeronautics and Space Administration. The Observatory was made possible by the generous financial support of the W.~M.~Keck Foundation. The authors wish to recognise the significant cultural role and reverence that the summit of Maunakea has always held within the Native Hawaiian community. We are most fortunate to have the opportunity to conduct observations from this mountain.

\bmhead{Author contributions}
A.J.S.~wrote most of the paper, with contributions from K.V.G.C., G.G.K., T.J., and G.F.L\@. A.J.S.~and K.V.G.C.~made the figures. K.G.~discovered the strong lens system \lensname. K.G., A.J.S., K.-V.H.T., T.J., G.F.L., and T.M.B.~contributed to the HST proposals and observing strategy. A.J.S.~and H.S.~performed the HST data reduction. G.G.K.~performed follow-up observations using Keck/LRIS with contributions from T.M.B., and the subsequent data reduction and analysis. A.J.S.~measured the velocity dispersion from the Keck/LRIS spectra. K.V.G.C., T.J., Y.C., and S.M.R.~contributed to planning, data acquisition, and reduction for the Keck/NIRES and Keck/KCWI observations. K.V.G.C., G.G.K., N.S., and T.M.B.~measured the redshifts. A.J.S.~performed the lens and dynamical modelling. K.V.G.C., G.G.K., K.-V.H.T., K.G., T.J., G.F.L., N.S., T.M.B., and R.C.R.~commented on the paper.


\bmhead{Competing interests} The authors declare no competing interests.

\bmhead{Additional information} Correspondence and requests for materials should be addressed to Anowar J.~Shajib.

%
%
%

%
%
%
%

\begin{appendices}




\end{appendices}


\bibliography{ajshajib_active}

\end{document}